\documentclass[journal=jctcce,manuscript=article]{achemso}
\usepackage{color}
\usepackage{array}
\usepackage{mathtools}
\usepackage{multirow}
\usepackage{amsmath}
\usepackage{amssymb}
\usepackage{graphicx}
\usepackage{placeins}

\makeatletter

\usepackage{chemformula}
\usepackage[version=3]{mhchem}
\usepackage{xcolor}
\usepackage{longtable}
\usepackage{tablefootnote}
\usepackage{tcolorbox}
\usepackage{enumerate}
\usepackage{multirow}
\usepackage{subcaption}
\usepackage[hidelinks,implicit=false]{hyperref}

\newcommand{\onlinecite}[1]{\hspace{-2 ex} \citenum{#1}}

\author{Jieru Chen}
\altaffiliation{These authors contributed equally to this work}
\author{Chaoqun Zhang}
\altaffiliation{These authors contributed equally to this work}
\author{Jiachen Li}
\author{Tianyu Zhu}
\email{tianyu.zhu@yale.edu}
\affiliation{Department of Chemistry, Yale University, New Haven, CT 06520, USA}

\title
  {Equation-of-Motion Distinguishable Cluster Theory for Charged Excitations from Molecules to Solids}

\makeatother

\begin{document}

\begin{abstract}
\setlength{\emergencystretch}{1em}
We develop equation-of-motion distinguishable cluster (EOM-DC) methods for charged excitations in molecules and solids.
Starting from EOM-DC with singles and doubles (EOM-DCSD), we introduce EOM-DCSD-X, which restores selected exchange contributions between ground-state and EOM doubles amplitudes.
For the GW50 molecular benchmark, EOM-DCSD-X yields mean absolute errors below 0.1~eV for both ionization potentials and electron affinities relative to $\Delta$CCSD(T), comparable to those of equation-of-motion coupled cluster singles and doubles (EOM-CCSD) and substantially smaller than those of $G_0W_0$ with either PBE or Hartree-Fock starting points.
For hydrogen chains, the advantage of both EOM-DC methods over EOM-CCSD grows with chain length.
For H$_{40}$, EOM-DCSD-X reduces the fundamental gap error from 0.52 to 0.20~eV relative to $\Delta$CCSD(T).
We further formulate a distinguishable cluster Green's function impurity solver within interacting-bath dynamical embedding theory to enable band gap predictions of solids in the thermodynamic limit.
Across ten semiconductors and insulators, EOM-DCSD-X systematically lowers the EOM-CCSD band gaps, reducing the mean signed error from 0.27 to 0.02~eV and the root-mean-square error from 0.44 to 0.33~eV relative to zero-point-corrected experimental values.
These results highlight the potential of EOM-DCSD variants to improve upon EOM-CCSD predictions of band gaps in extended systems.
\end{abstract}

\section{Introduction}
Charged excitations determine the ionization potentials (IPs) and electron affinities (EAs) of molecules as well as the quasiparticle band structures of solids.
Accurate predictions of these excitation energies are essential for interpreting photoemission spectra and determining fundamental energy gaps.\cite{golzeGWCompendiumPractical2019}
Within Kohn-Sham density functional theory (DFT), commonly used semilocal functionals tend to underestimate the fundamental band gaps of semiconductors and insulators.\cite{cohenInsightsCurrentLimitations2008,borlidoLargeScaleBenchmark2019}
The $GW$ approximation incorporates dynamical screening through an energy-dependent self-energy and is widely used to predict quasiparticle energies and fundamental gaps in molecules and solids.\cite{golzeGWCompendiumPractical2019,hedinNewMethodCalculating1965,reiningGWApproximationContent2018,zhuAllElectronGaussianBasedG0W02021}
In the one-shot $G_0W_0$ approach, the resulting excitation energies can depend substantially on the mean-field starting point.\cite{fuchsQuasiparticleBandStructure2007,brunevalBenchmarkingStartingPoints2013}
Self-consistency can reduce this dependence but does not guarantee \mbox{a more accurate spectrum}.\cite{leiGaussianbasedQuasiparticleSelfconsistent2022,maromBenchmark$GW$Methods2012,carusoBenchmarkGWApproaches2016,grumetQuasiparticleApproximationFully2018}

Equation-of-motion coupled cluster (EOM-CC) theory\cite{emrichExtensionCoupledCluster1981,stantonEquationMotionCoupledcluster1993,krylovEquationofmotionCoupledclusterMethods2008} has attracted growing interest as a systematically improvable approach to predicting quasiparticle band structures in solids.
McClain et~al.\ pioneered the application of periodic EOM-CC with singles and doubles (EOM-CCSD) to quasiparticle band structures of solids, including diamond and silicon.\cite{mcclainGaussianBasedCoupledClusterTheory2017}
Subsequent efforts have focused on obtaining reliable band gaps in the thermodynamic limit (TDL).
The slow convergence of EOM-CCSD band gaps with $k$-point sampling has motivated detailed studies of finite-size effects and the development of extrapolation schemes,\cite{voPerformancePeriodicEOMCCSD2024,Moerman2025FiniteSize,moermanExploring2025} and a distributed-memory implementation has enabled calculations on $k$-meshes as dense as $6\times6\times6$.\cite{Li2026PeriodicCCSD}
In our recent benchmark of ten semiconductors and insulators,\cite{liResolvingFinitesizeErrors2026} we used interacting-bath dynamical embedding theory (ibDET), a systematically improvable quantum embedding method,\cite{liInteractingBathDynamicalEmbedding2024,venturellaLowScalingManyBody2026} to reach $k$-meshes of up to $10\times10\times10$.
EOM-CCSD yielded a mean absolute error of 0.32~eV relative to experiment, compared with 0.56~eV for $G_0W_0$@PBE, but it overestimated the band gap in eight of the ten solids, with a mean signed error of 0.27~eV.\cite{liResolvingFinitesizeErrors2026}
The largest errors occurred for ZnO and MgO, two oxides with substantial ionic character, for which EOM-CCSD overestimated the band gaps by approximately 0.8-1.0~eV.

Including triple excitations offers a systematic route beyond EOM-CCSD but remains computationally demanding for periodic systems.
We therefore ask whether equation-of-motion distinguishable cluster theory with singles and doubles (EOM-DCSD) could improve band gap predictions for solids while retaining the formal scaling and molecular accuracy of EOM-CCSD.\cite{shaalanalagAccuratePredictionVertical2022,langeRelationEquationofMotionCoupledCluster2018}
Kats and Manby introduced the distinguishable cluster (DC) approximation to improve the description of bond dissociation.\cite{katsCommunicationDistinguishableCluster2013}
DCSD, a member of the family of modified coupled cluster methods,\cite{bartlettAdditionSubtractionCoupledcluster2006,huntingtonPCCSDParameterizedCoupledcluster2010} removes exchange contributions between double excitations and rescales selected terms to retain two-electron exactness and particle-hole symmetry.\cite{katsCommunicationDistinguishableCluster2013,katsCommunicationDistinguishableCluster2014}
Of particular relevance to solids, the DC doubles equations can be derived by screening the Coulomb interaction at the level of the direct random phase approximation.\cite{katsDistinguishableClusterApproach2016}
EOM-DCSD has been studied primarily for neutral molecular excitations.\cite{rishiAssessingDistinguishableCluster2016,rishiExcitedStatesModified2017,rishiDarkDoublyExcited2023}
In a recent benchmark of 150 predominantly singly excited states from QUEST3, EOM-DCSD reduced the mean absolute deviation from CC3 by more than half compared with EOM-CCSD.\cite{katsElemCojlJuliaPackage2026}
Meanwhile, early applications of EOM-DCSD to charged excitations were limited to the IPs of a few small molecules.\cite{rishiAssessingDistinguishableCluster2016}
To our knowledge, EOM-DCSD has not been systematically benchmarked for molecular IPs and EAs, and it has not been applied to band gaps of solids.
A further open question is whether the exchange contributions removed in ground-state DCSD should also be omitted from the coupling between ground-state and EOM doubles amplitudes.

In this work, we implement IP- and EA-EOM-DCSD and introduce EOM-DCSD-X, a variant that restores the exchange contribution of the ring diagram while leaving the ground-state DCSD equations unchanged.
Building on coupled cluster Green's function methods,\cite{nooijenCoupledClusterApproach1992,nooijenCoupledClusterGreens1993,pengGreensFunctionCoupledCluster2018,zhuCoupledclusterImpuritySolvers2019,sheeExploringCoupledCluster2022,laughonPeriodicCoupledClusterGreens2022} we develop a DC Green's function (DCGF) solver for periodic calculations within ibDET.\cite{liInteractingBathDynamicalEmbedding2024}
We benchmark both variants against $\Delta$CCSD(T) reference values for the GW50 molecular set\cite{vansettenGW100BenchmarkingG0W02015,marieSimilarityRenormalizationGroup2023} and $\Delta$CCSDT results for a subset of 40 molecules.
We then use hydrogen chains with open boundary conditions to track how errors in IPs, EAs, and fundamental gaps evolve with system size.
Throughout, we include $G_0W_0$ calculations with Hartree-Fock and PBE starting points for comparison.
Finally, we benchmark the band gaps predicted by EOM-DCSD-X against EOM-CCSD and experiment for ten semiconductors and insulators, using identical embedding and TDL extrapolation procedures.
We find that EOM-DCSD-X retains accuracy comparable to that of EOM-CCSD for molecules and increasingly improves upon it in longer hydrogen chains.
For solids, EOM-DCSD-X predicts systematically smaller band gaps than EOM-CCSD, with a reduction in the root-mean-square error from 0.44 to 0.33~eV.

\section{Theory} 
\label{sec:theory}

\subsection{IP-EOM-DCSD and EA-EOM-DCSD}
\label{sec:ip-ea-eom-dcsd}

\begin{figure}[h]
    \centering
\includegraphics[width=0.7\linewidth]{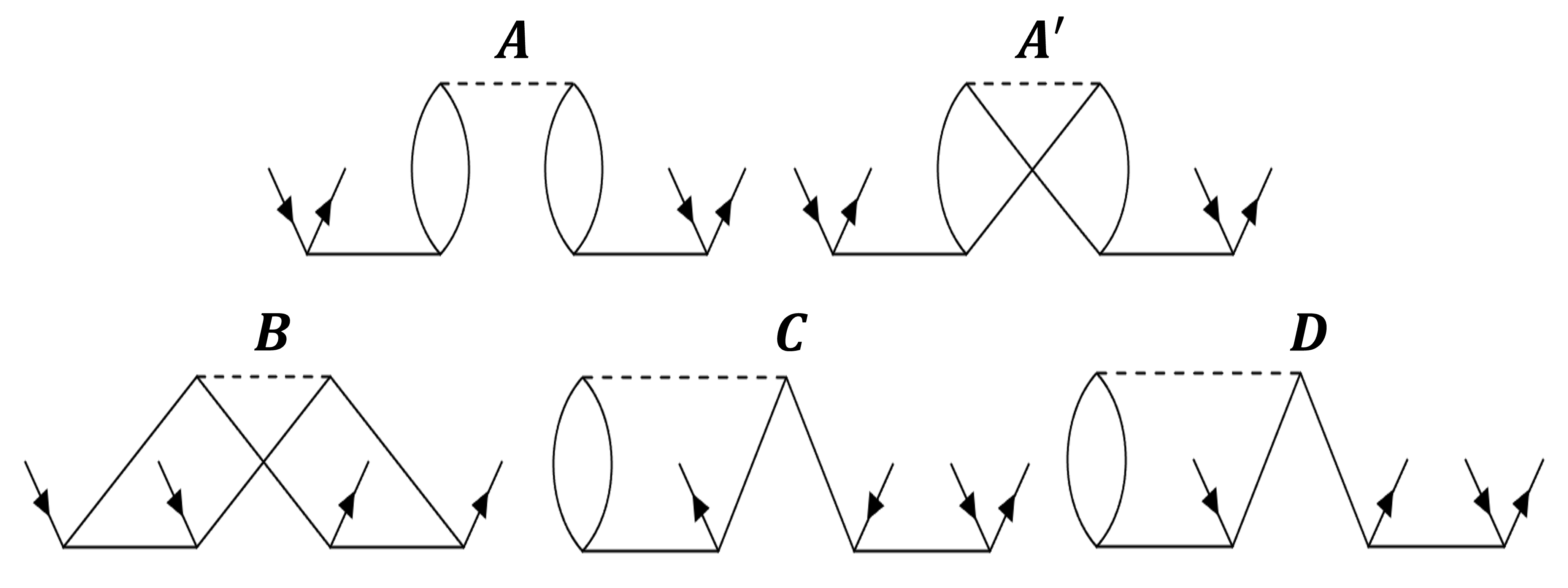}
\caption{Goldstone diagrams for coupled cluster doubles (CCD) amplitude equations with quadratic $t_2$ contributions. The Coulomb ($A$) and exchange ($A^{\prime}$) parts of the ring diagram are plotted separately with non-antisymmetrized integrals.}
\label{fig:diagram}
\end{figure}

The DC approximation was motivated by the hypothesis that long-range exchange interaction between double excitations can impair the description of bond dissociation in truncated coupled cluster theory.
It eliminates the exchange part of the ring diagram ($A^{\prime}$ in Fig.~\ref{fig:diagram}) and modifies other quadratic terms while retaining particle-hole symmetry \cite{katsCommunicationDistinguishableCluster2013}.
The quadratic $t_2$ terms in the distinguishable cluster doubles (DCD) amplitude equations can be expressed as diagrams $A+C/2+D/2$, compared to $A+A^{\prime}+B+C+D$ for coupled cluster doubles (CCD).
The DCSD approximation is then formulated by incorporating single excitations into DCD to account for orbital relaxation, thereby recovering two-electron exactness \cite{katsCommunicationDistinguishableCluster2014}.
The ground-state DCSD working equations for spin-restricted spatial orbitals are given in Refs.~\citenum{katsCommunicationDistinguishableCluster2014} and~\citenum{katsDistinguishableClusterApproach2016}.

The equation-of-motion formalism was developed based on the linear response of the ground-state DCSD equations \cite{rishiAssessingDistinguishableCluster2016,rishiExcitedStatesModified2017}.
The EOM-DCSD equations thus carry the corresponding diagrammatic modifications into the neutral or charged excited-state problem.
The charged excitation energies are obtained by solving the eigenvalue problem $\boldsymbol{\sigma}=H^{\mathrm{EOM}}\mathbf{r}=\omega\mathbf{r}$, where $H^{\mathrm{EOM}}$ denotes the effective Hamiltonian $H^{\mathrm{IP}}$ or $H^{\mathrm{EA}}$ in the corresponding electron-removal or electron-addition sector, with $\mathrm{IP}=\omega_{\mathrm{IP}}$ and $\mathrm{EA}=-\omega_{\mathrm{EA}}$.
The resulting one-hole and two-hole-one-particle components of the IP-EOM-DCSD sigma vector are
\begin{equation}
    \sigma_{i}=-F_{ki}r_{k}+F_{ld}\bigl(2r_{il}^{d}-r_{li}^{d}\bigr)-\bigl(2W_{klid}-W_{lkid}\bigr)r_{kl}^{d}.
    \label{eq:eomdcsd_ip_1}
\end{equation}
\begin{equation}
    \begin{aligned}\sigma_{ij}^{b}={} & -W_{kbij}r_{k}+F_{bd}^{\prime}r_{ij}^{d}-F_{ki}^{\prime}r_{kj}^{b}-F_{lj}^{\prime}r_{il}^{b}\\
 & +\bigl(2W^{\prime}_{lbdj}-W^{\prime}_{lbjd}\bigr)r_{il}^{d}-W^{\prime}_{kbdj}r_{ki}^{d}-W^{\prime}_{kbid}r_{kj}^{d}\\
 &+W^{\prime}_{klij}r_{kl}^{b}-\tfrac{1}{2}t_{ij}^{cb}\bigl[2(kc|ld)-(kd|lc)\bigr]r_{kl}^{d}.
\end{aligned}
\label{eq:eomdcsd_ip_2}
\end{equation}
The one-particle and two-particle-one-hole components of the EA-EOM-DCSD sigma vector are
\begin{equation}
    \sigma^{a}=F_{ac}r^{c}+F_{ld}\bigl(2r_{l}^{ad}-r_{l}^{da}\bigr)+\bigl(2W_{alcd}-W_{aldc}\bigr)r_{l}^{cd}.
    \label{eq:eomdcsd_ea_1}
\end{equation}
\begin{equation}
    \begin{aligned}\sigma_{j}^{ab}={} & W_{abcj}r^{c}+F_{ac}^{\prime}r_{j}^{cb}+F_{bd}^{\prime}r_{j}^{ad}-F_{lj}^{\prime}r_{l}^{ab}\\
 & +\bigl(2W^{\prime}_{lbdj}-W^{\prime}_{lbjd}\bigr)r_{l}^{ad}-W^{\prime}_{lajc}r_{l}^{cb}-W^{\prime}_{lbcj}r_{l}^{ca}\\
 & +W^{\prime}_{abcd}r_{j}^{cd}-\tfrac{1}{2}t_{kj}^{ab}\bigl[2(kc|ld)-(kd|lc)\bigr]r_{l}^{cd}.
\end{aligned}
\label{eq:eomdcsd_ea_2}
\end{equation}
The indices $i,j,k,l,m$ and $a,b,c,d,e$ denote occupied and virtual orbitals, respectively, while $p,q,r,s$ denote general orbitals.
Repeated indices are summed following Einstein's convention.
$t$ and $r$ denote the ground-state DCSD and EOM amplitudes, respectively.
$F$ and $W$ are the conventional EOM-CCSD intermediates of the similarity-transformed Hamiltonian, evaluated using the DCSD amplitudes.
Their definitions are provided in the Supporting Information.
The DC approximation modifies selected intermediates, denoted by $F^\prime$ and $W^\prime$, as follows:
\begin{equation}
    \begin{aligned}
F_{ki}^{\prime} & =F_{ki}-\tfrac{1}{2}\bigl[2(kc|ld)-(kd|lc)\bigr]t_{il}^{cd},\\
F_{ac}^{\prime} & =F_{ac}+\tfrac{1}{2}\bigl[2(kc|ld)-(kd|lc)\bigr]t_{kl}^{ad}.
\end{aligned}
\label{eqn:Fprime}
\end{equation}
\begin{equation}
    \begin{aligned}
W^{\prime}_{klij} & =W_{klij}-(kc|ld)t_{ij}^{cd},\\
W^{\prime}_{abcd} & =W_{abcd}-(kc|ld)t_{kl}^{ab},\\
W^{\prime}_{kaci} & =(kc|ai)-t_{l}^{a}W_{lkic}+t_{i}^{d}(kc|ad)+2(kc|ld)t_{il}^{ad}-(kc|ld)t_{li}^{ad},\\
W^{\prime}_{kbid} & =(ki|bd)-t_{l}^{b}W_{klid}+t_{i}^{c}(kc|bd).
\end{aligned}
\label{eqn:Wprime}
\end{equation}
$f_{pq}$ and $(pq|rs)$ are the Fock matrix elements and two-electron integrals in the molecular orbital representation.
The modification to the $F$ intermediates reflects the factor of $1/2$ applied to diagrams $C$ and $D$, while removal of diagram $B$ gives the corrections to $W_{klij}$ and $W_{abcd}$.
The same rescaling accounts for the factors of $1/2$ in the last terms of Eqs.~(\ref{eq:eomdcsd_ip_2}) and~(\ref{eq:eomdcsd_ea_2}).
Removal of the exchange contribution $A^\prime$ from the ring diagram gives $W^{\prime}_{kaci}$ and $W^{\prime}_{kbid}$ in Eq.~(\ref{eqn:Wprime}).

\subsection{EOM-DCSD-X formalism}
\label{sec:eom-dcsd-x}

Consistency with the ground-state amplitude equations does not by itself establish that the same exchange approximation is appropriate for charged excitations.
The elimination of diagram $A^\prime$ in the response equations removes the ring-exchange contribution to the coupling between the ground-state amplitudes $t_2$ and the EOM amplitudes $r_2$.
These couplings physically differ from the $t_2$-$t_2$ interactions in the ground-state equations.
To assess the role of exchange in these couplings, we introduce EOM-DCSD-X.
It restores diagram $A^\prime$ in the EOM effective Hamiltonian while keeping the ground-state DCSD amplitudes unchanged.
The corresponding intermediates are
\begin{equation}
    \begin{aligned}
W^{\prime}_{kaci}(\text{EOM-DCSD-X}) & =(kc|ai)-t_{l}^{a}W_{lkic}+t_{i}^{d}(kc|ad)\\
&+\bigl[2(kc|ld)-(kd|lc)\bigr]t_{il}^{ad}-(kc|ld)t_{li}^{ad},\\
W^{\prime}_{kbid}(\text{EOM-DCSD-X}) & =(ki|bd)-t_{l}^{b}W_{klid}+t_{i}^{c}(kc|bd) - (kc|ld)t_{il}^{cb}.
\end{aligned}
\label{eqn:WprimeX}
\end{equation}
In the diagrammatic language, EOM-DCSD-X keeps the same $A+C/2+D/2$ diagrams in the ground-state DCSD but uses $A+A^{\prime}+C/2+D/2$ in constructing the response and the effective Hamiltonian.
For two-electron systems, IP-EOM-DCSD is exact, whereas restoring diagram $A^\prime$ in EOM-DCSD-X breaks this exactness without affecting the ground-state energy.
Its effect on charged excitation energies is assessed in the benchmarks below.

\subsection{DCGF solver in ibDET}
\label{sec:dcgf-ibdet}

Following the coupled cluster Green's function (CCGF) formalism,\cite{nooijenCoupledClusterApproach1992,nooijenCoupledClusterGreens1993,pengGreensFunctionCoupledCluster2018,zhuCoupledclusterImpuritySolvers2019,sheeExploringCoupledCluster2022,laughonPeriodicCoupledClusterGreens2022} we define the retarded distinguishable cluster Green's function (DCGF) as $G_{pq}(\omega)=G_{pq}^{+}(\omega)+G_{pq}^{-}(\omega)$, where the electron-addition and electron-removal components are
\begin{subequations}
\label{eq:dcgf}
\begin{align}
G_{pq}^{+}(\omega) &= \langle\Phi_0|(1+\Lambda)\bar{a}_p
    \left[\omega-H^{\mathrm{EA}}+i\eta\right]^{-1}
    \bar{a}_q^\dagger|\Phi_0\rangle,
    \label{eq:dcgf-ea}\\
G_{pq}^{-}(\omega) &= \langle\Phi_0|(1+\Lambda)\bar{a}_q^\dagger
    \left[\omega+H^{\mathrm{IP}}+i\eta\right]^{-1}
    \bar{a}_p|\Phi_0\rangle.
    \label{eq:dcgf-ip}
\end{align}
\end{subequations}
Here, $|\Phi_0\rangle$ is the HF reference determinant, $\eta$ is a positive broadening parameter, and \mbox{$\bar{a}_p=e^{-T}a_pe^T$} and \mbox{$\bar{a}_q^\dagger=e^{-T}a_q^\dagger e^T$} are the similarity-transformed annihilation and creation operators, respectively.
The cluster operator $T=T_1+T_2$ and the de-excitation operator $\Lambda=\Lambda_1+\Lambda_2$ are determined by solving the ground-state DCSD amplitude and Lagrange multiplier equations, respectively.
The matrix-vector products for $H^{\mathrm{IP}}$ and $H^{\mathrm{EA}}$ are given in Eqs.~\eqref{eq:eomdcsd_ip_1}-\eqref{eq:eomdcsd_ip_2} and \eqref{eq:eomdcsd_ea_1}-\eqref{eq:eomdcsd_ea_2}, respectively.
For EOM-DCSD-X, the corresponding intermediates are replaced by those in Eq.~\eqref{eqn:WprimeX}.
In practice, we evaluate Eqs.~\eqref{eq:dcgf-ea} and~\eqref{eq:dcgf-ip} by solving the frequency-dependent linear equations along the real frequency axis using the iterative GCROT$(m,k)$ algorithm.\cite{hickenSimplifiedFlexibleVariant2010}

\begin{samepage}
We employ DCGF as the impurity solver within ibDET, with HF as the low-level theory.
Following our previous work,\cite{liResolvingFinitesizeErrors2026} we define the impurity as the intrinsic atomic orbitals (IAOs)\cite{kniziaIntrinsicAtomicOrbitals2013} and projected atomic orbitals (PAOs) of all atoms in the unit cell.\cite{cuiEfficientImplementationInitio2020,zhuEfficientFormulationInitio2020}
The embedding space is expanded with three sets of bath orbitals constructed from the mean-field one-particle density matrix, the mean-field Green's function, and the cluster-specific MP2 density matrix.\cite{nusspickelSystematicImprovabilityQuantum2022}
The bare Coulomb interactions are retained among all impurity and bath orbitals.\cite{liInteractingBathDynamicalEmbedding2024}
The self-energy obtained from DCGF through the Dyson equation is transformed back to the full orbital space, from which the momentum-resolved spectral function and quasiparticle band structure are obtained.
\par
\end{samepage}

\section{Computational Details}
\label{sec:comDetails}
We implemented ground-state DCSD, IP- and EA-EOM-DCSD, and their EOM-DCSD-X variants based on PySCF.\cite{sunPySCFPythonbasedSimulations2018,sunPythonSimulationsChemistry2026}
We further implemented DCGF as an impurity solver for ibDET\cite{liInteractingBathDynamicalEmbedding2024} in the fcDMFT package.\cite{zhuEfficientFormulationInitio2020,zhuAllElectronGaussianBasedG0W02021,zhuInitioFullCell2021,liRestoringTranslationalSymmetry2024,zhuTowardExactQuantum2026}
We used the GW50 benchmark set\cite{vansettenGW100BenchmarkingG0W02015,marieSimilarityRenormalizationGroup2023} to assess molecular IPs, EAs, and fundamental gaps with the Cartesian aug-cc-pVTZ basis set.\cite{ccpvxzBtoNe,kendallElectronAffinitiesFirst1992,woonGaussianBasisSets1993}
All electrons were correlated in the GW50 calculations.
We recomputed the $\Delta$CCSD(T) reference IPs and EAs for all GW50 molecules and used these values throughout this work.
We also performed $\Delta$CCSDT calculations for 40 systems in GW50 as an independent reference.
Hydrogen-chain calculations were performed for H$_{2n}$, $n=1,\ldots,20$, with open boundary conditions, a uniform interatomic distance of 1.0~\AA, and the cc-pVDZ basis set.\cite{ccpvxzBtoNe}
All molecular $\Delta$CCSD(T) and $\Delta$CCSDT calculations were performed with CFOUR,\cite{stantonCFOURCoupledclusterTechniques,matthewsCoupledclusterTechniquesComputational2020} using unrestricted HF references for GW50 and restricted open-shell HF references for the hydrogen chains.
We report the first IP and EA from the EOM calculations.
The $G_0W_0$ calculations were performed with fcDMFT using HF ($G_0W_0$@HF) and PBE\cite{PBE} ($G_0W_0$@PBE) starting points.
The quasiparticle equations were solved using Newton's method.
When the $G_0W_0$ quasiparticle equation for a given orbital had multiple solutions, we selected the highest-energy solution for the HOMO and the lowest-energy solution for the LUMO.\cite{vansettenGW100BenchmarkingG0W02015}

We studied the band gaps of ten semiconductors and insulators: LiF, LiCl, BN, BP, C (diamond), MgO, AlP, Si, SiC, and ZnO (zinc blende).
The lattice constants and conduction-band minimum locations were taken from Ref.~\citenum{liResolvingFinitesizeErrors2026} and are listed in Table~S7.
All periodic HF and PBE calculations were carried out with Gaussian density fitting in PySCF.
The cc-pVDZ-PP basis set and the corresponding effective core potential were used for Zn,\cite{petersonSystematicallyConvergentBasis2005} and the GTH-HF-rev pseudopotential\cite{hartwigsenRelativisticSeparableDualspace1998} and the GTH-cc-pVDZ basis set\cite{yeCorrelationConsistentGaussianBasis2022} were used for all other elements.
Assuming similar basis-set dependence for EOM-DCSD(-X) and EOM-CCSD, we estimated the basis-set correction from the change in the full-system EOM-CCSD band gap upon increasing the basis set from double-zeta to quadruple-zeta on a $2\times2\times2$ $k$-mesh.\cite{liResolvingFinitesizeErrors2026}
For the larger-basis calculations, we used cc-pVTZ-PP for Zn and GTH-cc-pVQZ for all other elements.
For each solid, we applied the same correction to all EOM methods and $k$-meshes (Table~S18).
Finite-size Coulomb divergence corrections were not used.

The $G_0W_0$@PBE band gaps were taken from Ref.~\citenum{liResolvingFinitesizeErrors2026}.
For $G_0W_0$@HF, we obtained the full-system band gaps from the differences between the relevant peak positions in the density of states calculated with the full $G_0W_0$ self-energy.
These band gaps were used both for the cubic extrapolation of the $G_0W_0$@HF results to the TDL following Ref.~\citenum{liResolvingFinitesizeErrors2026} and as references for the extrapolations of embedding results described in Section~\ref{sec:gap-extrapolation}.
We reanalyzed the EOM-CCSD results of Ref.~\citenum{liResolvingFinitesizeErrors2026} using the same $G_0W_0$@HF reference gaps and extrapolation procedures as for EOM-DCSD(-X).
This leads to small differences in the $G_0W_0$@HF and EOM-CCSD band gaps compared with our previous work.

\section{Results and Discussion}
\label{sec:results}
\subsection{Small molecules in the GW50 set}
Table~\ref{table:gw50} summarizes the mean signed errors (MSE) and mean absolute errors (MAE) of the IPs, EAs, and fundamental gaps for the GW50 benchmark.
\begin{table}[htbp]
    \centering
    \caption{Mean signed errors (MSE) and mean absolute errors (MAE) of ionization potentials (IPs), electron affinities (EAs), and fundamental gaps in eV for the GW50 benchmark set. The $\Delta$CCSD(T) and $\Delta$CCSDT references cover 50 and 40 molecules, respectively.}
    \begin{tabular}{llccccccc}
        \hline\hline
         & & \multicolumn{3}{c}{MSE (in eV)} &
          & \multicolumn{3}{c}{MAE (in eV)}\\
        & & IP & EA & Gap & &  IP & EA & Gap \\
        \hline
\multirow{5}{10em}{$\Delta$CCSD(T) reference}
&EOM-CCSD & 0.02 & 0.00 & 0.02 &  & 0.07 & 0.03 & 0.07 \\
&EOM-DCSD & $-0.10$ & 0.00 & $-0.10$ &  & 0.12 & 0.03 & 0.12 \\
&EOM-DCSD-X & $-0.06$ & 0.00 & $-0.06$ &  & 0.09 & 0.02 & 0.09 \\
&$G_0W_0$@HF & 0.27 & $-0.03$ & 0.30 &  & 0.29 & 0.12 & 0.39 \\
&$G_0W_0$@PBE & $-0.86$ & $-0.15$ & $-0.70$ &  & 0.86 & 0.34 & 0.70 \\
\hline
\multirow{5}{10em}{$\Delta$CCSDT reference}
&EOM-CCSD & 0.03 & $-0.01$ & 0.04 &  & 0.06 & 0.02 & 0.07 \\
&EOM-DCSD & $-0.07$ & 0.00 & $-0.07$ &  & 0.10 & 0.02 & 0.10 \\
&EOM-DCSD-X & $-0.04$ & 0.00 & $-0.04$ &  & 0.08 & 0.02 & 0.07 \\
&$G_0W_0$@HF & 0.25 & $-0.07$ & 0.31 &  & 0.27 & 0.11 & 0.38 \\
&$G_0W_0$@PBE & $-0.83$ & $-0.19$ & $-0.64$ &  & 0.83 & 0.31 & 0.64 \\
        \hline\hline
    \end{tabular}
    \label{table:gw50}
\end{table}
The comparisons against $\Delta$CCSD(T) and $\Delta$CCSDT give similar trends in the errors.
For this molecular benchmark, the errors of the two $G_0W_0$ methods considered here are substantially larger than those of the EOM methods.
$G_0W_0$@PBE systematically underestimates IPs and fundamental gaps, with MAEs of approximately 0.6-0.9 eV relative to the $\Delta$CC references.
$G_0W_0$@HF, in contrast, overestimates IPs and fundamental gaps.
These results suggest the starting-point dependence of the one-shot $G_0W_0$ approach and are consistent with previous molecular benchmarks.\cite{vansettenGW100BenchmarkingG0W02015,marieSimilarityRenormalizationGroup2023}

Among the EOM methods, EOM-CCSD remains the most accurate for IPs and fundamental gaps in the GW50 set.
Its MAEs for IPs, EAs, and fundamental gaps are all below 0.1~eV.
The smaller errors for EAs than for IPs agree with previous benchmark results.\cite{shaalanalagAccuratePredictionVertical2022}
EOM-DCSD systematically underestimates IPs and thus fundamental gaps, while its EA accuracy is similar to that of EOM-CCSD.
Restoring exchange in EOM-DCSD-X reduces, but does not eliminate, this bias.
Nevertheless, EOM-DCSD-X yields MAEs below 0.1~eV for IPs, EAs, and fundamental gaps relative to $\Delta$CCSD(T).
For the 40 molecules with $\Delta$CCSDT reference values, EOM-DCSD-X and EOM-CCSD yield nearly identical MAEs for EAs and fundamental gaps, while the IP MAE is slightly larger for EOM-DCSD-X (0.08 vs 0.06~eV).

\subsection{Hydrogen chains}
\begin{figure}[h]
    \centering
\includegraphics[width=1\linewidth]{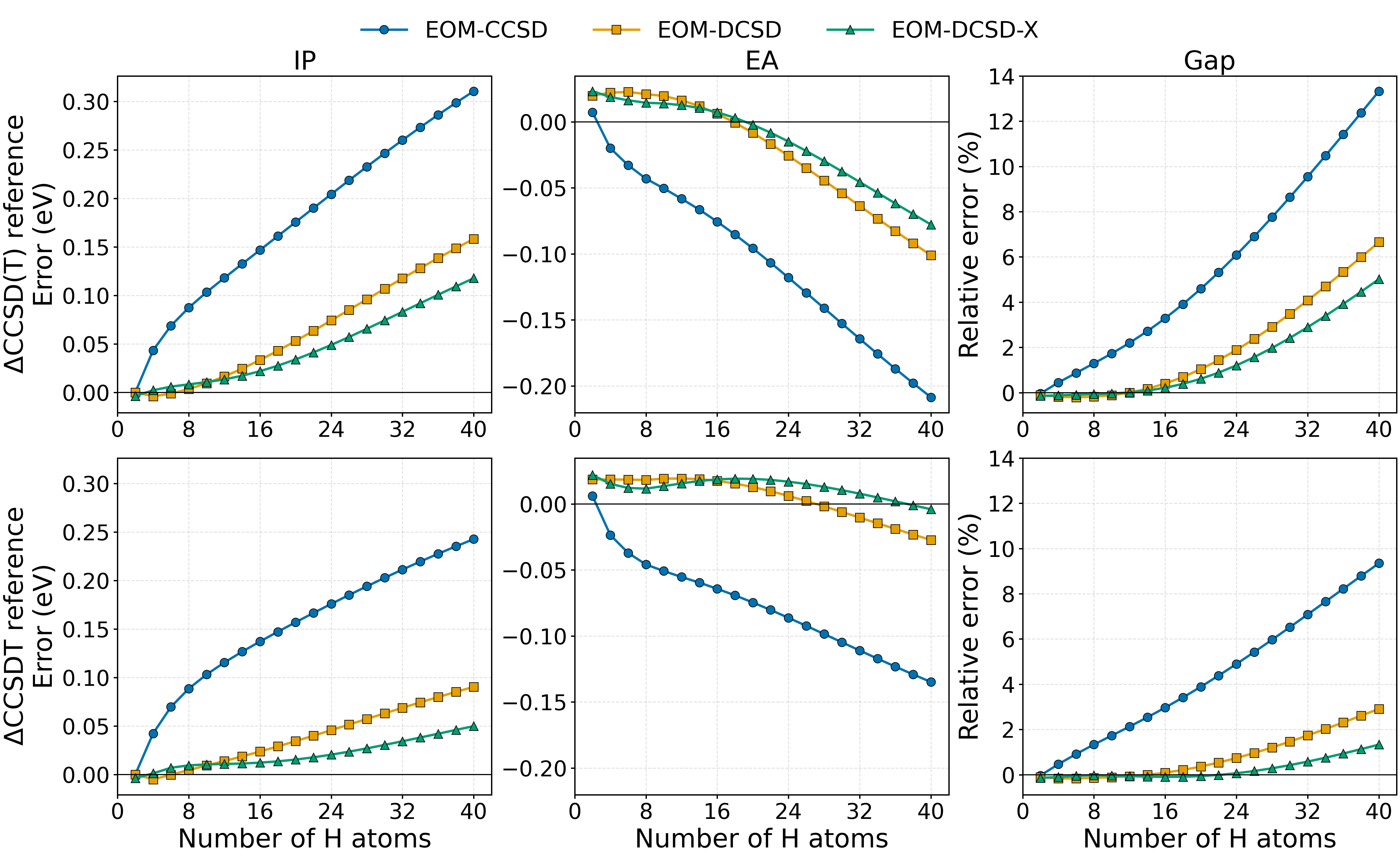}
\caption{Signed errors in ionization potentials (IPs) and electron affinities (EAs) in eV and relative errors in fundamental gaps (\%) for hydrogen chains H$_{2n}$, $n=1,\ldots,20$. The top and bottom rows correspond to the $\Delta$CCSD(T) and $\Delta$CCSDT references, respectively.}
\label{fig:hchain}
\end{figure}

Moerman et~al.\ used dimerized hydrogen chains to investigate the tendency of EOM-CCSD to overestimate band gaps in solids.\cite{moermanExploring2025}
They found that the overestimation of fundamental gaps increases with chain length and correlates with decreasing single-excitation character.
To examine the long-range behavior of the EOM-DCSD methods and assess whether they can alleviate this overestimation, we calculated IPs, EAs, and fundamental gaps for uniformly spaced hydrogen chains H$_{2n}$, $n=1,\ldots,20$, with open boundary conditions.
Figure~\ref{fig:hchain} shows the errors as a function of chain length. The errors for two representative examples (H$_4$ and H$_{40}$) are summarized in Table \ref{table:hchain}.

The fundamental gaps decrease with increasing chain length, reaching approximately 4~eV for H$_{40}$.
The $G_0W_0$ approximations have substantially larger errors than the EOM methods (Table~\ref{table:hchain}).
As observed for the GW50 molecules, $G_0W_0$@HF generally overestimates the gap, whereas $G_0W_0$@PBE underestimates it.
For H$_{40}$, the corresponding errors relative to $\Delta$CCSD(T) are approximately 1.0 and $-1.3$~eV, respectively.

\FloatBarrier
\begin{table}[!htbp]
    \centering
    \caption{Signed errors (in eV) in ionization potentials (IPs), electron affinities (EAs), and fundamental gaps for H$_4$ and H$_{40}$ relative to $\Delta$CCSD(T).}
    \begin{tabular}{lccccccc}
        \hline\hline
         & \multicolumn{3}{c}{H$_4$} &
          & \multicolumn{3}{c}{H$_{40}$}\\
        & IP & EA & Gap & &  IP & EA & Gap \\
        \hline
EOM-CCSD & 0.04 & $-0.02$ & 0.06 &  & 0.31 & $-0.21$ & 0.52 \\
EOM-DCSD & 0.00 & 0.02 & $-0.03$ &  & 0.16 & $-0.10$ & 0.26 \\
EOM-DCSD-X & 0.00 & 0.02 & $-0.02$ &  & 0.12 & $-0.08$ & 0.20 \\
$G_0W_0$@HF & 0.18 & 0.02 & 0.15 &  & 0.79 & $-0.23$ & 1.03 \\
$G_0W_0$@PBE & $-0.38$ & 0.22 & $-0.61$ &  & $-0.57$ & 0.72 & $-1.28$ \\
        \hline\hline
    \end{tabular}
    \label{table:hchain}
\end{table}

\begingroup
\clubpenalty=10000
For all hydrogen chains from H$_4$ to H$_{40}$, EOM-DCSD reduces the absolute fundamental-gap error of EOM-CCSD by at least 50\% relative to both $\Delta$CCSD(T) and $\Delta$CCSDT.
EOM-DCSD lowers the IPs and fundamental gaps relative to EOM-CCSD, as it does for GW50, but this reduction substantially improves the agreement with the references.
EOM-DCSD-X further improves the accuracy as the chain length grows.
For H$_{40}$, the gap error relative to $\Delta$CCSD(T) decreases from 0.52~eV with EOM-CCSD to 0.26~eV with EOM-DCSD and 0.20~eV with EOM-DCSD-X.
The corresponding errors relative to $\Delta$CCSDT are 0.38, 0.12, and 0.05~eV, respectively.
These results motivate us to examine how restoring exchange in EOM-DCSD affects band gap predictions for periodic solids.
\par\endgroup

\subsection{Band gaps in semiconductors and insulators}

\subsubsection{Band gap extrapolation for MgO and SiC}
\label{sec:gap-extrapolation}
We next use interacting-bath dynamical embedding theory (ibDET) to benchmark band gap predictions for ten semiconductors and insulators.
We first compare EOM-DCSD, EOM-DCSD-X, and EOM-CCSD for MgO and SiC as representative examples of ionic and covalent solids, respectively.
The ibDET band gaps are subject to two sources of error arising from the finite embedding space and the finite sampling of the Brillouin zone.
Following Ref.~\citenum{liResolvingFinitesizeErrors2026}, we first extrapolate the embedded band gaps to the full-system limit at each fixed $k$-mesh and then extrapolate the resulting full-system band gaps to the TDL.

\begingroup
\setdisplayskipstretch{0.8}
\captionsetup[figure]{skip=6pt}
In the first step, we linearly extrapolate the embedded band gaps against the corresponding $G_0W_0$@HF embedding errors,
\begin{equation}
    \begin{aligned}
    E_{\mathrm{emb}}^{M}
    &= E_{\mathrm{full}}^{M}
    + A\left(
    E_{\mathrm{emb}}^{\mathrm{HF+GW}}
    - E_{\mathrm{full}}^{G_0W_0\mathrm{@HF}}
    \right),
    \end{aligned}
\label{eqn:emb-extrap}
\end{equation}
where $M$ denotes EOM-DCSD, EOM-DCSD-X, or EOM-CCSD, and $A$ is a fitting parameter.
$E_{\mathrm{emb}}^M$ and $E_{\mathrm{full}}^M$ denote the embedded and full-system band gaps obtained with method $M$, respectively.
HF+GW represents ibDET calculations in which HF is used as the low-level theory and $G_0W_0$@HF as the impurity solver.
Up to six embedding spaces containing $N_{\mathrm{occ}}^{\mathrm{emb}}=65$, 70, 75, 80, 85, and 90 occupied orbitals are used in the fitting.
The number of virtual embedding orbitals for each space is set to $N_{\mathrm{vir}}^{\mathrm{emb}} = 3N_{\mathrm{occ}}^{\mathrm{emb}}$.
Figure~\ref{fig:extrapolation} illustrates the extrapolation for EOM-DCSD-X with the GTH-cc-pVDZ basis set, where the $y$-intercept gives the full-system band gap.

\begin{figure}[htb]
  \centering
  \includegraphics[width=0.72\linewidth]{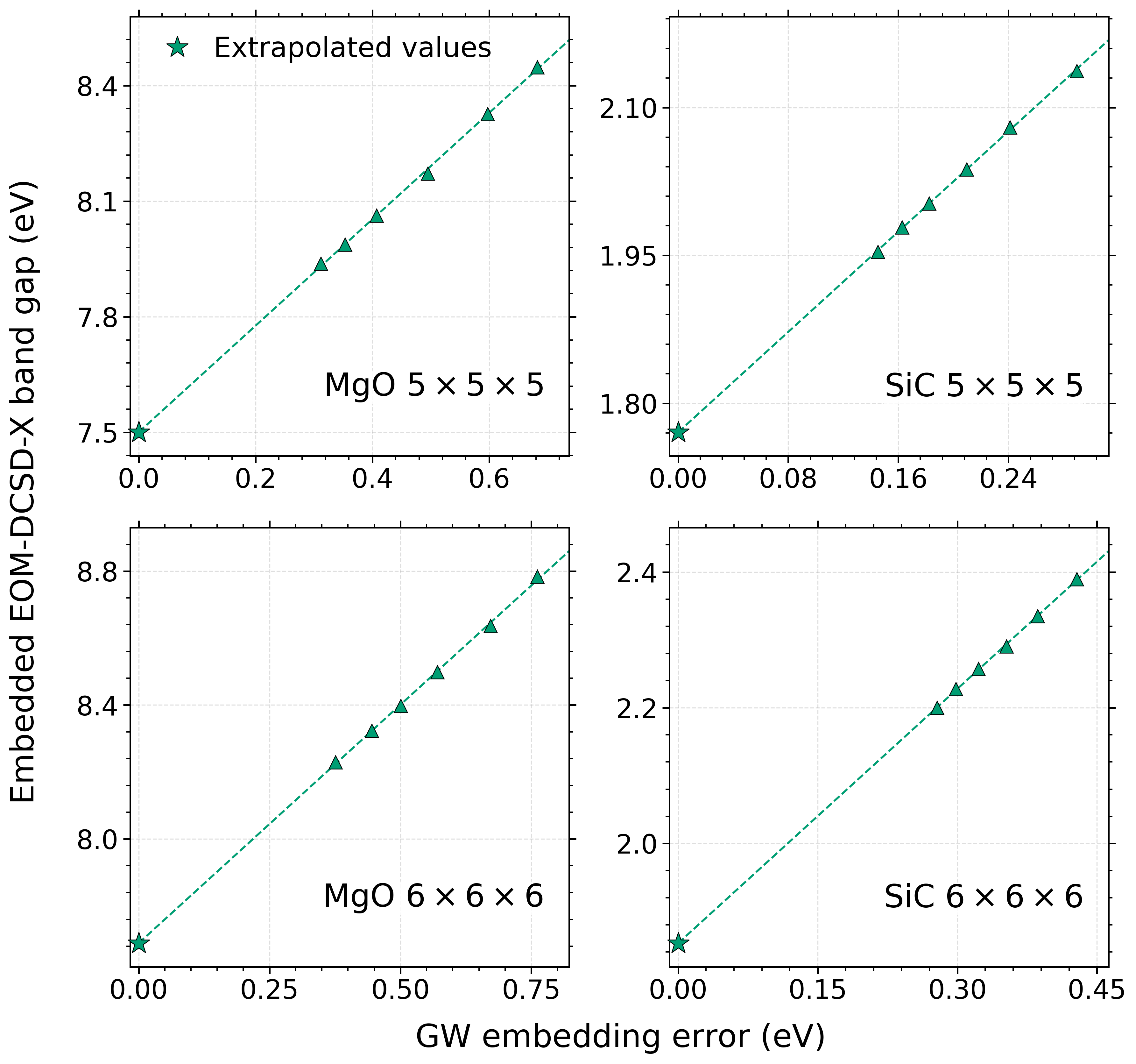}
  \caption{Extrapolations of embedded EOM-DCSD-X band gaps against $G_0W_0$@HF embedding errors to the full-system limit for MgO and SiC at fixed $k$-meshes. The $G_0W_0$@HF embedding error is defined as the difference between the HF+GW and full-system $G_0W_0$@HF band gaps. Stars indicate the extrapolated values.}
  \label{fig:extrapolation}
\end{figure}

In the second step, we estimate the TDL by linearly fitting the full-system band gaps obtained from Eq.~(\ref{eqn:emb-extrap}) with $k$-meshes ranging from $5 \times 5 \times 5$ to $8 \times 8 \times 8$ against the corresponding $G_0W_0$@HF finite-size errors,
\begin{equation}
    \begin{aligned}
    E_{N_k}^{M}
    &= E_{\mathrm{TDL}}^{M}
    + B\left(
    E_{\mathrm{TDL}}^{G_0W_0\mathrm{@HF}}
    - E_{N_k}^{G_0W_0\mathrm{@HF}}
    \right),
    \end{aligned}
\label{eqn:tdl-extrap}
\end{equation}
where $N_k$ is the total number of $k$-points and $B$ is a fitting parameter.

\begin{figure}[htbp]
  \centering
  \includegraphics[width=0.72\linewidth]{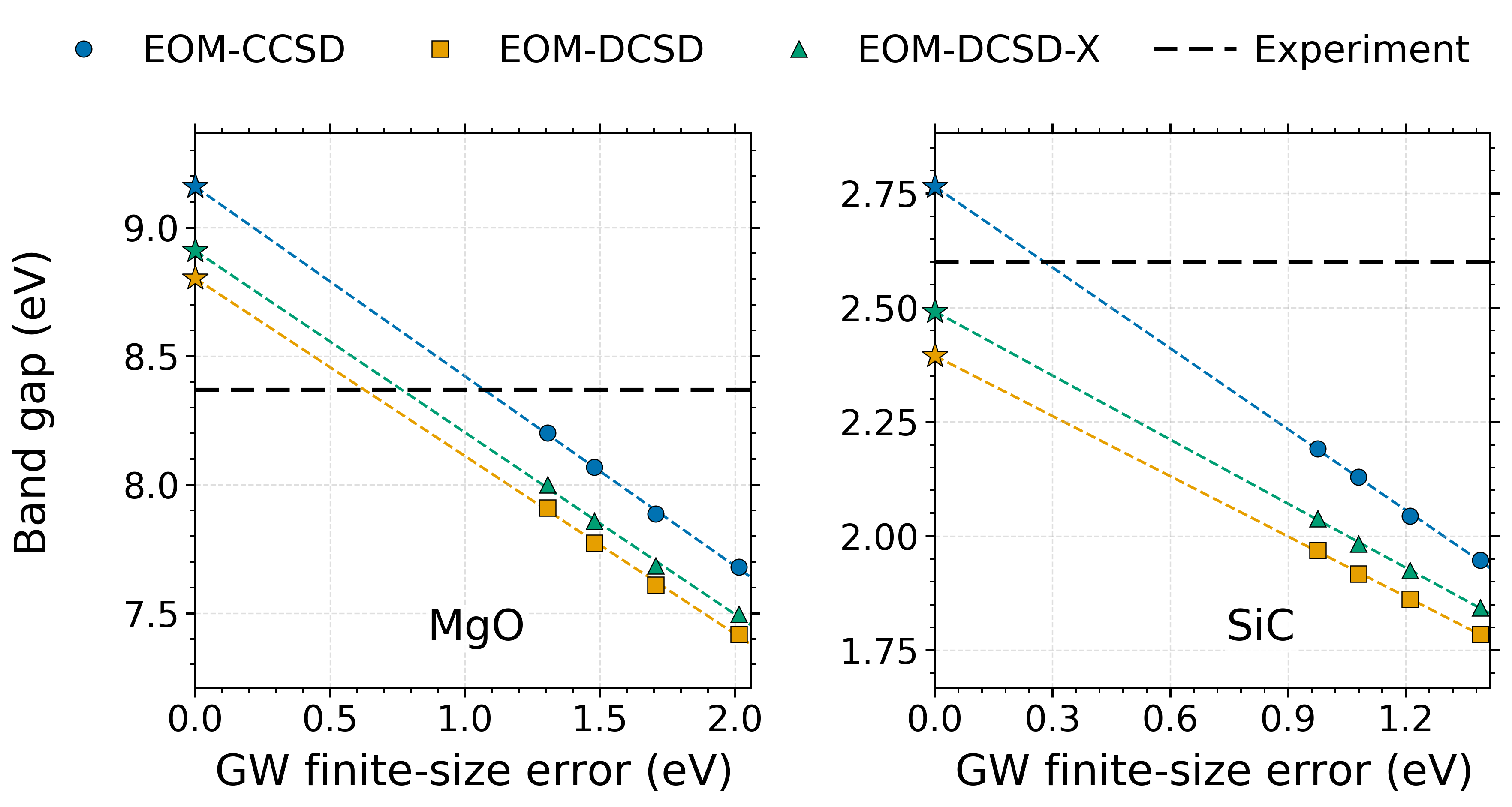}
  \caption{Thermodynamic-limit extrapolations of EOM-CCSD, EOM-DCSD, and EOM-DCSD-X band gaps for MgO and SiC obtained from ibDET calculations. The horizontal axis shows the $G_0W_0$@HF finite-size error defined in Eq.~(\ref{eqn:tdl-extrap}). Stars indicate the extrapolated values. Black dashed lines indicate the experimental band gaps with zero-point renormalization removed.}
  \label{fig:embedding-error}
\end{figure}
\endgroup
\FloatBarrier

As shown in Fig.~\ref{fig:embedding-error}, EOM-DCSD lowers both gaps relative to EOM-CCSD, consistent with the molecular benchmark.
The extrapolated EOM-DCSD gaps are 8.80~eV for MgO and 2.39~eV for SiC.
This reduction improves agreement with experiment for MgO but slightly increases the absolute error for SiC.
Restoring exchange in EOM-DCSD-X increases both gaps by approximately 0.1~eV compared to EOM-DCSD.
Relative to EOM-CCSD, the absolute error of EOM-DCSD-X decreases from 0.79 to 0.54~eV for MgO and from 0.16 to 0.11~eV for SiC.
This more balanced performance motivates the use of EOM-DCSD-X for the broader set of solids.

\subsubsection{EOM-DCSD-X band gaps across ten solids}

Table~\ref{tab:band-gap-comparison} compares the calculated band gaps in the thermodynamic limit with experimental values corrected for zero-point renormalization.
For all ten solids, $G_0W_0$@PBE underestimates the band gaps, whereas $G_0W_0$@HF overestimates them, with MAEs of 0.56 and 1.89~eV, respectively.
The MAEs are substantially smaller for EOM-CCSD (0.32~eV) and EOM-DCSD-X (0.28~eV).
EOM-DCSD-X yields a nearly uniform downward shift of approximately 0.2-0.3~eV relative to EOM-CCSD across all ten solids.
This shift largely removes the average positive bias in EOM-CCSD, reducing the mean signed error from 0.27 to 0.02~eV and the root-mean-square error from 0.44 to 0.33~eV.

\begin{table}[h]
\caption{Thermodynamic-limit band gaps (eV) obtained from
$G_0W_0$@PBE, $G_0W_0$@HF, EOM-CCSD, and EOM-DCSD-X for ten solids.
The $G_0W_0$@PBE band gaps were taken from Ref.~\citenum{liResolvingFinitesizeErrors2026}.
Experimental gaps are reported with zero-point renormalization (ZPR) removed.
The observed experimental gaps are shown in parentheses.
ZPR corrections were taken from Ref.~\citenum{engelZeropointRenormalizationBand2022}, except for BP and LiCl, for which values from Ref.~\citenum{shangAssessmentMassFactor2021} were used.
MSE, MAE, RMSE, and MARE denote the mean signed error, mean absolute error, root-mean-square error, and mean absolute relative error, respectively.}
\label{tab:band-gap-comparison}
\centering
\resizebox{\textwidth}{!}{%
\begin{tabular}{lccccc}
\hline\hline
System & $G_0W_0$@PBE & $G_0W_0$@HF & EOM-CCSD &
EOM-DCSD-X & Exp. w/o ZPR (obs.) \\
\hline
LiF  & 13.84 & 17.28 & 15.94 & 15.71 & 15.43 (14.2$\pm$0.2\cite{piacentiniThermoreflectanceLiF121976}) \\
LiCl &  8.96 & 11.46 & 10.11 &  9.89 &  9.84 (9.4\cite{Baldini1970})$^{a}$ \\
BN   &  6.36 &  8.59 &  6.68 &  6.40 &  6.62 (6.22$\pm$0.03\cite{raffertyDirectIndirectTransitions1998}) \\
BP   &  1.98 &  3.78 &  2.13 &  1.95 &  2.2, 2.5 (2.1\cite{madelungSemiconductorsBasicData2012}, 2.4\cite{madelungGroupIVElements2002})$^{b}$ \\
C    &  5.61 &  7.58 &  5.75 &  5.52 &  5.80 (5.48\cite{chengBandgapEvolutionDiamond2023}) \\
MgO  &  7.57 & 10.83 &  9.16 &  8.91 &  8.37 (7.83$\pm$0.02\cite{whitedExcitonThermoreflectanceMgO1973}) \\
AlP  &  2.41 &  4.34 &  2.68 &  2.46 &  2.60 (2.51$\pm$0.01\cite{monemarFundamentalEnergyGaps1973})$^{c}$ \\
Si   &  1.11 &  2.87 &  1.32 &  1.12 &  1.23 (1.17\cite{madelungSemiconductorsBasicData2012}) \\
SiC  &  2.44 &  4.37 &  2.76 &  2.49 &  2.60 (2.42\cite{madelungSemiconductorsBasicData2012}) \\
ZnO  &  2.52 &  6.15 &  4.48 &  4.16 &  3.52 (3.28\cite{kimStructuralReconstructionHexagonal2003})$^{d}$ \\
\hline
MSE (eV)  & $-0.56$ & 1.89 & 0.27 & 0.02 & \\
MAE (eV)  & 0.56 & 1.89 & 0.32 & 0.28 & \\
RMSE (eV) & 0.73 & 1.92 & 0.44 & 0.33 & \\
MARE      & 10.3\% & 52.2\% & 7.0\% & 7.1\% & \\
\hline\hline
\end{tabular}%
}
\begin{flushleft}
$^{a}$ For LiCl, the reference value was estimated from the peak position in Fig. 5 of Ref. \onlinecite{Baldini1970}.\\
$^{b}$ For BP, the midpoint of the reported experimental no-ZPR values was used in the error statistics.\\
$^{c}$ For AlP, the reference value was taken as the indirect $\Gamma\rightarrow X$ excitonic band gap.\\
$^{d}$ For zinc blende ZnO, the reference gap was estimated from the zinc blende optical gap of 3.28 eV by adding the wurtzite ZnO exciton binding energy of 60 meV \cite{tekeExcitonicFineStructure2004} and ZPR correction of 175 meV \cite{engelZeropointRenormalizationBand2022}.
\end{flushleft}
\end{table}

However, the absolute error decreases for five solids and increases for the other five.
The largest improvements occur for the ionic solids LiF, LiCl, MgO, and ZnO.
For ZnO, which remains the largest outlier for both methods, EOM-DCSD-X reduces the overestimation of the band gap from 0.96 to 0.64~eV.
The reduction in the overall RMSE arises primarily from the smaller errors for MgO and ZnO.
For the remaining eight solids, both methods yield an RMSE of approximately 0.23~eV.
On the other hand, lowering the gaps increases the existing underestimation for BP and diamond and changes the small positive errors for AlP, BN, Si, and SiC into negative errors.
The mean absolute relative error (MARE) remains essentially unchanged (7.0\% for EOM-CCSD and 7.1\% for EOM-DCSD-X).

\FloatBarrier

\section{Conclusion}
\label{summarySec}

\begin{samepage}
We have investigated EOM-DCSD for charged excitations in molecules and solids and introduced EOM-DCSD-X, which restores selected exchange contributions between ground-state and EOM doubles amplitudes.
For the GW50 benchmark, restoring exchange reduces the underestimation of IPs and fundamental gaps by EOM-DCSD, bringing its accuracy close to that of EOM-CCSD.
For hydrogen chains, both DC variants improve on EOM-CCSD as the chains become longer.
\par\end{samepage}

\begin{samepage}
Using DCGF as an impurity solver in ibDET, we find that EOM-DCSD-X lowers the EOM-CCSD band gaps by approximately 0.2-0.3~eV across all ten solids.
This shift largely removes the systematic overestimation of band gaps by EOM-CCSD, although the reduction in RMSE arises primarily from improved predictions for MgO and ZnO.
While EOM-DCSD-X still overestimates the fundamental gap of H$_{40}$, it underestimates the band gaps of six of the ten solids.
These results suggest that hydrogen chains may have limited predictive power as model systems for assessing the accuracy of charged-excitation methods in solids.
\par\end{samepage}

Overall, EOM-CCSD and EOM-DCSD-X provide a more accurate and balanced description of fundamental gaps across the molecular and solid-state systems studied here than $G_0W_0$ with either PBE or HF starting points.
Nevertheless, achieving a systematic improvement over EOM-CCSD across different classes of materials remains a challenge.
An important direction for future work is to explore alternative treatments of selected diagrammatic contributions in EOM-CC and EOM-DC methods to reduce the large band gap errors observed for ionic solids.
Extending our quantum embedding framework to higher-order EOM-CC methods would also enable a systematic assessment of the role of higher excitations in band gap predictions.

\section*{Data and Software Availability}
The data supporting this study are provided in the manuscript and Supporting Information.
The fcDMFT package is available at \url{https://github.com/ZhuGroup-Yale/fcdmft}.

\section*{Supporting Information}
The Supporting Information defines the EOM-CCSD intermediates and gives benchmark data for the GW50 set and hydrogen chains.
For solids, it includes lattice constants, band-edge locations, and raw data for TDL extrapolations and basis-set corrections.

\begin{acknowledgement}
The work was primarily supported by the National Science Foundation (Grant CHE-2337991).
The quantum embedding software infrastructure development was supported by the National Science Foundation under Grant No.~OAC-2513473.
We thank Ke Liao for helpful discussions and the Yale Center for Research Computing for providing computing resources.
We used OpenAI Codex (GPT 6-6.2 Sol and 6-6.3 Astra) and Claude (Opus 5.5) to assist with managing calculations, processing numerical data, and drafting and editing the manuscript.
We verified the results and take full responsibility for the content of this work.
\end{acknowledgement}

\clearpage
\begingroup
\exhyphenpenalty=250 
\bibliography{ref}
\endgroup
\clearpage

\begin{tocentry}
    \begin{center}
    \includegraphics[width=1\textwidth]{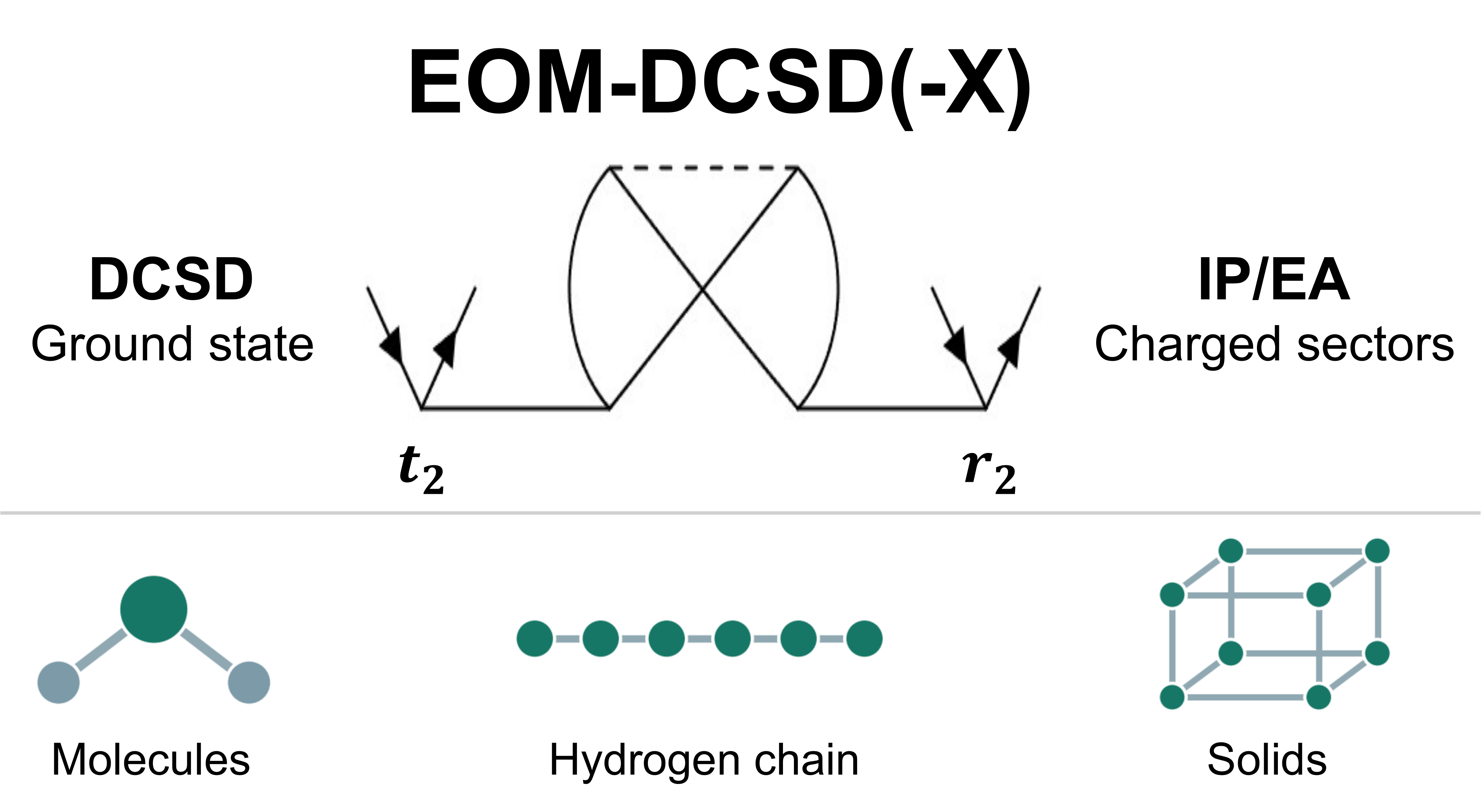}
    \end{center}
\end{tocentry}

\end{document}